\RequirePackage{lineno}
\documentclass[%
reprint,
superscriptaddress,
 amsmath,amssymb,
 aps,
 floatfix,
]{revtex4-2}

\usepackage{graphicx}
\usepackage{placeins}
\usepackage{xcolor}
\usepackage{natbib}
\usepackage[hidelinks]{hyperref}
\usepackage{amsmath,amssymb,amsfonts}
\usepackage{xspace}
\usepackage{booktabs}
\usepackage[bottom]{footmisc}
\graphicspath{{figures_v2/}}

\newcommand{\sqrtsNN}{\ensuremath{\sqrt{s_{\mathrm{NN}}}}\xspace}
\newcommand{\mpt}{\ensuremath{\langle p_{\rm T} \rangle}\xspace}
\newcommand{\ppt}{\ensuremath{p_{\rm T}}\xspace}
\newcommand{\auau}{\ensuremath{\rm Au+Au}\xspace}
\newcommand{\pbpb}{\ensuremath{\rm Pb+Pb}\xspace}
\newcommand{\pp}{\ensuremath{\rm p+p}\xspace}
\newcommand{\Nch}{\ensuremath{N_{\mathrm{ch}}}\xspace}
\newcommand{\Nfwd}{\ensuremath{N_{\mathrm{fwd}}}\xspace}
\newcommand{\NTS}{\ensuremath{N_{\mathrm{TS}}}\xspace}
\newcommand{\ampt}{AMPT-SM\xspace}
\newcommand{\cent}[2]{$#1$--$#2\%$}
\newcommand{\tbd}[1]{{\color{red}[#1]}}
\newcommand{\img}[1]{\IfFileExists{figures_v2/#1}{\includegraphics[width=\linewidth]{#1}}{\fbox{\parbox[c][0.6\linewidth][c]{0.9\linewidth}{\centering\tbd{\scriptsize\detokenize{#1}}}}}}
\newcommand{\threepanel}[3]{%
\begin{minipage}[t]{0.325\linewidth}\centering\img{#1}\\[-1pt](a)\end{minipage}\hfill
\begin{minipage}[t]{0.325\linewidth}\centering\img{#2}\\[-1pt](b)\end{minipage}\hfill
\begin{minipage}[t]{0.325\linewidth}\centering\img{#3}\\[-1pt](c)\end{minipage}}
\newcommand{\panelw}[2]{\begin{minipage}[t]{0.40\linewidth}\centering\img{#1}\\[-1pt](#2)\end{minipage}}

\begin{document}

\title{Model dependence of machine-learning estimates of impact parameter and transverse spherocity in \auau collisions at $\sqrt{s_{\mathrm{NN}}}=200$~GeV}

\author{M.~U.~Ashraf}
\email{muashraf@wayne.edu}
\affiliation{Department of Physics and Astronomy, Wayne State University, 666 W. Hancock, Detroit, Michigan 48201, USA}%

\author{G.~Nigmatkulov}
\email{gnigmat@uic.edu}
\affiliation{Department of Physics, University of Illinois Chicago, 845 W. Taylor St., Chicago, IL 60607, USA}%

\author{J. Singh}
\email{jagbir.singh@cern.ch}
\affiliation{Instituto de Alta Investigaci\'on, Universidad de Tarapac\'a, Casilla 7D, Arica, 1000000, Chile}%



\begin{abstract}

We study the event-by-event estimation of the impact parameter ($b$) and transverse spherocity ($S_0$) in Au+Au collisions at $\sqrt{s_{\mathrm{NN}}}=200$~GeV using machine learning. Gradient-boosted decision trees (XGBoost) and deep neural networks (DNNs) are trained separately on events generated with the multi-phase transport model (AMPT) with string melting, PYTHIA~8 Angantyr, and HIJING. The trained models are then applied to the other generators, without retraining, to investigate the dependence of the predictions on the input observables and on the event generator used for training. Using the forward charged-particle multiplicity alone, $b$ is estimated with a mean absolute error (MAE) of 0.41--0.47~fm, approximately 10--15\% lower than with midrapidity inputs. For $S_0$, the charged-particle multiplicity and reduced second-order flow vector ($q_2$) give an MAE of 0.046-0.051 and reproduce approximately 50--60\% of its variance within centrality classes. XGBoost and DNNs give similar results, indicating that the choice of input observables is more important than the regression method. The forward-multiplicity estimator of $b$ shows smaller biases when applied to a different event generator, while the $S_0$ estimator exhibits weak generator dependence.
\end{abstract}

\maketitle

\section{Introduction}
\label{sec1}

Experiments at the Relativistic Heavy Ion Collider (RHIC) and the Large Hadron Collider (LHC) provide an opportunity to study strongly interacting QCD matter at high temperatures and energy densities. Under these conditions, a deconfined state of quarks and gluons, known as the quark-gluon plasma (QGP), is formed~\cite{STAR:2005gfr,PHENIX:2004vcz,BRAHMS:2004adc,PHOBOS:2004zne}. Due to its short lifetime of a few fm/$c$, the properties of the QGP are studied through final-state particles produced in heavy-ion collisions. The impact parameter ($b$), defined as the transverse distance between the centers of the two colliding nuclei, characterizes the collision geometry and governs the extent and shape of the nuclear overlap region~\cite{Miller:2007ri}. Since $b$ cannot be measured directly, events are classified according to centrality using charged-particle multiplicities measured at midrapidity or forward rapidity. However, events within the same centrality class can have different momentum-space distributions. These differences can be studied using event-shape observables such as transverse spherocity ($S_0$), where smaller values correspond to jet-like events and larger values indicate isotropic particle production~\cite{Banfi:2010xy}. In \pp collisions, $S_0$ has been used to study the contributions of soft and hard processes to particle production~\cite{Ortiz:2015yxa,ALICE:2019dfi}. Model studies of nucleus-nucleus collisions have also shown differences in identified-particle spectra, yield ratios, and anisotropic flow between $S_0$-selected event classes at LHC energies~\cite{Prasad:2020spherocity}.

Machine-learning (ML) methods have been used in various applications in high-energy and nuclear physics~\cite{Carleo:2019ptp,Armitage:2018own,Radovic:2018dip,Albertsson:2018maf}. In heavy-ion collisions, ML regression methods have been applied to estimate the impact parameter from final-state observables~\cite{Bass:1993vx,Bass:1996ez,David:1994qc,Xiang:2022ImpactDL,Li:2021ImpactPRC,Yue:2026ImpactCrossModel}. In a previous study~\cite{Mallick:2021wop}, a machine-learning approach based on gradient-boosted decision trees was employed to estimate the impact parameter ($b$) and transverse spherocity ($S_0$) in simulated \pbpb collisions at LHC energies using the charged-particle pseudorapidity density ($dN_{\mathrm{ch}}/d\eta$), the charged-particle multiplicity in the transverse azimuthal region ($N_{\mathrm{TS}}$), and the mean transverse momentum ($\langle p_T\rangle$) as input observables. More recently, $S_0$ was estimated in \auau collisions at $\sqrtsNN=200$~GeV using the midrapidity multiplicity, mean transverse mass, and elliptic flow ($v_2$) that is sensitive to the reaction plane~\cite{Basak:2025idd}. These studies motivate further investigation into which experimentally accessible observables provide the most information on $b$ and $S_0$, and how the predictions depend on the event generator used for training~\cite{Li:2021ImpactPRC,Yue:2026ImpactCrossModel}.

In this work, we investigate both questions for \auau collisions at $\sqrtsNN=200$~GeV using generator-level simulations. We employ the AMPT model with string melting, PYTHIA~8 Angantyr, and HIJING, which adopt similar approaches to modeling the collision geometry but differ in their treatment of particle production. Based on the correlations with $b$ and $S_0$ over minimum-bias events and within centrality classes, we use the forward charged-particle multiplicity ($N_{\mathrm{fwd}}$) to estimate $b$, and the midrapidity charged-particle multiplicity ($N_{\mathrm{ch}}$) and reduced second-order flow vector ($q_2$) to estimate $S_0$. For comparison, we also evaluate the midrapidity input observables used in Ref.~\cite{Mallick:2021wop} on the same generated events using XGBoost and the same training procedure. This allows us to compare the input sets under identical conditions. To study the neural network model dependence, models trained on each of the three generators are applied to the other two without retraining. Section~\ref{sec:method} describes the event generators, observables, and ML methods, Sec.~\ref{sec:Results} presents the results, and Sec.~\ref{sec:conclusions} summarizes the findings.

\section{Event Generation and Analysis Methodology}
\label{sec:method}

\subsection{Event generators}
\label{sec:generators}

The Multi-Phase Transport (AMPT) model describes the evolution of heavy-ion collisions from initial particle production through partonic interactions, hadronization, and hadronic rescattering~\cite{Wang:1991hta,Zhang:1997ej,Lin:2004en}. The initial conditions are provided by HIJING~\cite{Wang:1991hta}. In the string-melting (SM) version used in this study, excited strings are converted into quarks and antiquarks, which undergo partonic scatterings through Zhang's Parton Cascade~\cite{Zhang:1997ej}. Hadronization takes place through quark coalescence, followed by hadronic rescattering and decays described by the ART model~\cite{Lin:2004en,Li:1995pr}. The \ampt model describes charged-particle multiplicities, \ppt spectra, and anisotropic flow at RHIC energies~\cite{Lin:2004en,Ma:2016,Xu:2011}. We use AMPT v2.26t9b with string melting and the Au+Au input parameters: Lund fragmentation parameters $a=0.55$ and $b=0.15$, strong coupling $\alpha_s=0.33$, and parton screening mass $\mu=2.265$~fm$^{-1}$. The hadronic cascade uses $\mathrm{DT}=0.2$~fm/$c$ and $\mathrm{NTMAX}=150$. In the generated events, $\pi^{0}$, $K^{0}_{S}$, $\Lambda$, and $\phi$ are kept stable, and their charged decay products are therefore not included.

Two additional event generators are used to study the model dependence. PYTHIA~8 Angantyr~\cite{Bierlich:2018xfw, Bierlich:2022pfr} simulates nuclear collisions by combining nucleon-nucleon sub-collisions, without partonic or hadronic rescattering and the associated collective flow. Particles with $c\tau>10$~mm are kept stable. In Angantyr, the impact parameter $b$ is sampled from a two-dimensional Gaussian distribution, and each event is assigned a weight $w(b)\propto\exp[b^{2}/(2\sigma_{b}^{2})]$, with $\sigma_{b}=13.86$~fm, to recover the minimum-bias distribution. These weights are used throughout the analysis. HIJING~1.411~\cite{Wang:1991hta} describes particle production through minijet production and string fragmentation, without final-state interactions. Angantyr and HIJING produce approximately 20--35\% more charged particles than \ampt in $|\eta|<1$ and 10--25\% more in the forward acceptance defined below, while their \mpt is approximately 10--20\% lower. We generated approximately one million minimum-bias \auau events at $\sqrtsNN=200$~GeV with each of the three event generators: \ampt, PYTHIA~8 Angantyr, and HIJING.

\subsection{Targets and inputs}
\label{sec:Inputfeature}

The impact parameter is obtained directly from the generator, while the transverse spherocity is defined as~\cite{Banfi:2010xy,ALICE:2019dfi}:
\begin{equation}
S_{0} =
\frac{\pi^{2}}{4}\,
\min_{\hat{n}}
\left(
\frac{\sum_{i} \left| \vec{p}_{\mathrm{T},i} \times \hat{n} \right|}{\sum_{i} p_{\mathrm{T},i}}
\right)^{2},
\label{eq:S0}
\end{equation}
where $\vec{p}_{\mathrm{T},i}$ is the transverse momentum vector of particle $i$, and $\hat{n}$ is a unit vector in the transverse plane. The minimization is performed by scanning $\hat{n}$ in steps of $1^{\circ}$. Values of $S_{0}\rightarrow0$ correspond to jet-like events, while $S_{0}\rightarrow1$ indicates isotropic events. We calculate $S_{0}$ using charged particles with $\ppt>0.15$~GeV/$c$ and $|\eta|<1$, requiring at least three particles per event.

The input observables are chosen to match the acceptance of detectors used at RHIC. The forward multiplicity, \Nfwd, is defined as the number of charged particles, without a \ppt selection, in $2.0<|\eta|<4.9$, corresponding to the acceptance of the STAR Event Plane Detector (EPD)~\cite{Adams:2019fpo} and the sPHENIX Event Plane Detector (sEPD)~\cite{Belmont:2023fau}. The midrapidity multiplicity, \Nch, is calculated from charged particles with $\ppt>0.15$~GeV/$c$ and $|\eta|<1$, within the approximate acceptance of the central tracking detectors at RHIC. The azimuthal distribution of these particles is characterized by the reduced second-order flow vector:
\begin{equation}
q_{2}=\frac{|Q_{2}|}{\sqrt{\Nch}},\qquad Q_{2}=\sum_{j=1}^{\Nch}e^{2i\varphi_{j}},
\label{eq:q2}
\end{equation}
which measures the second-order azimuthal anisotropy without reference to the reaction plane. We also consider two other observables calculated from the same particles, the charged-particle multiplicity in the transverse region (\NTS), defined as the number of particles with $60^{\circ}<|\Delta\varphi|<120^{\circ}$, where $\Delta\varphi=\varphi-\varphi_{\mathrm{lead}}$ is the azimuthal angle relative to the leading particle (the particle with the highest \ppt), and the mean transverse momentum (\mpt). Together with \Nch, these observables form the midrapidity input set used in Ref.~\cite{Mallick:2021wop} for \pbpb collisions, where the pseudorapidity range was $|\eta|<0.8$. We use this set as a reference for comparison with our selected inputs.

The input observables are selected based on their correlations with $b$ and $S_0$, as discussed in Sec.~\ref{sec:corr}. We use \Nfwd to estimate $b$, while \Nch and $q_2$ are used for $S_0$. For comparison, we also train models to estimate $b$ using \Nch alone, the charged-particle multiplicity in $|\eta|<0.5$, corresponding to the STAR reference multiplicity acceptance, and the combination of \Nfwd and \Nch. For $S_0$, we also examine the effect of adding \Nfwd to the nominal inputs. Centrality classes are determined from percentiles of the \Nfwd distribution separately for each generator. Centrality classes are defined using percentiles of the \Nfwd distribution for each generator, with a small random offset added to resolve identical multiplicities at class boundaries. Events beyond 90\% centrality are excluded.

\subsection{Machine-learning regression}
\label{sec:ml_regression}
We use XGBoost~\cite{Friedman2001,ChenGuestrin2016} as the main regression model, trained separately for each target, input set, and event generator. Events from each generator are divided into training, validation, and test samples in a 70:15:15 ratio, using the same split across all input sets. Three configurations with maximum tree depths of 4, 6, and 8 and a learning rate of 0.05 are tested, with early stopping applied if the validation loss does not improve for 50 iterations. The Angantyr event weights are included in the training loss and performance evaluation. As a cross-check, we also train a fully connected deep neural network (DNN)~\cite{Hinton2006,dnn2015,Paszke2019} on the same events, testing three hidden-layer configurations ranging from $(64,64,64)$ to $(256,128,64)$. To study model dependence, models trained separately on AMPT-SM, PYTHIA~8 Angantyr, and HIJING are applied to the test samples from the other two generators without retraining.

For each target $X$, the residual is defined as $\Delta X=X^{\mathrm{pred}}-X^{\mathrm{true}}$. We evaluate the prediction performance using the mean absolute error, $\mathrm{MAE}=\langle|\Delta X|\rangle$, as in Ref.~\cite{Mallick:2021wop}, the root-mean-square error, $\mathrm{RMS}=\langle\Delta X^{2}\rangle^{1/2}$, the mean bias $\langle\Delta X\rangle$, and the coefficient of determination:
\begin{equation}
R^{2}=1-\frac{\sum_{i}(y_{i}-\hat{y}_{i})^{2}}{\sum_{i}(y_{i}-\bar{y})^{2}},
\end{equation}
where $y_i$, $\hat{y}_i$, and $\bar{y}$ are the true value, predicted value, and mean true value, respectively. All metrics are calculated using the test events.

For minimum-bias events, much of the variation in $S_0$ comes from its dependence on centrality. To evaluate the prediction performance at fixed centrality, we calculate $R^2$ separately in nine \Nfwd centrality classes covering 0--90\% and report the mean value. We also evaluate the selection purity, defined as the fraction of events in the lowest or highest 10\% of predicted $S_0$ that also belong to the corresponding 10\% of the true $S_0$ distribution within the same centrality class. For a random selection, the expected purity is 0.10.

\section{Results and Discussions}
\label{sec:Results}

\subsection{Comparison of the event generators}

\begin{figure*}[t]
\centering
\panelw{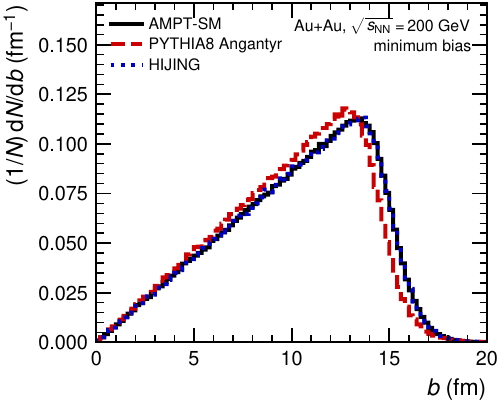}{a}\hspace{0.04\linewidth}\panelw{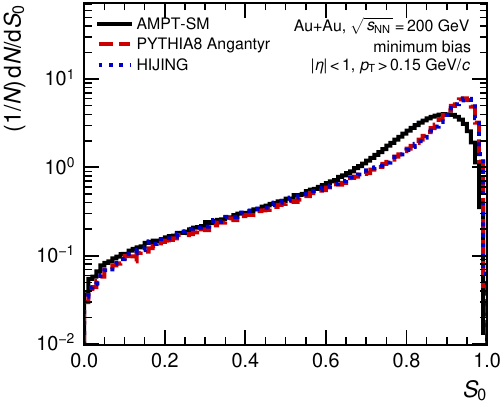}{b}
\caption{(Color online) Minimum-bias distributions of (a) the impact parameter $b$ and (b) the transverse spherocity $S_{0}$ for \auau collisions at $\sqrtsNN=200$~GeV generated with \ampt (solid), PYTHIA~8 Angantyr (dashed), and HIJING (dotted). The distributions are normalized to unit area, and $S_{0}$ is calculated using charged particles within $|\eta|<1$.}
\label{fig:gendist}
\end{figure*}

Figure~\ref{fig:gendist} compares the minimum-bias distributions of $b$ and $S_0$ from the three event generators. As shown in Fig.~\ref{fig:gendist}(a), the impact-parameter distributions of \ampt and HIJING agree over the full range, as expected since \ampt uses the HIJING initial state. The Angantyr distribution has a similar shape but falls off earlier at larger impact parameters, indicating a smaller inelastic cross section. The $S_0$ distributions show larger differences between the generators, as seen in Fig.~\ref{fig:gendist}(b). Angantyr and HIJING give nearly identical distributions, with mean values of approximately 0.80 and a sharp peak near $S_0\approx0.95$. In contrast, the \ampt distribution is shifted toward lower values, with a mean of approximately 0.77 and a broader peak near $S_0\approx0.90$. This difference is most noticeable in central and midcentral events, where the particle multiplicity is high. It is likely related to the collective expansion in \ampt~\cite{Choudhury:2026lnv}, which introduces azimuthal anisotropy in the momentum distribution. Such anisotropy favors a particular direction in the transverse plane and tends to reduce $S_0$, while Angantyr and HIJING do not include collective flow.

\subsection{Correlations between targets and inputs}
\label{sec:corr}

\begin{figure*}[t]
\centering
\panelw{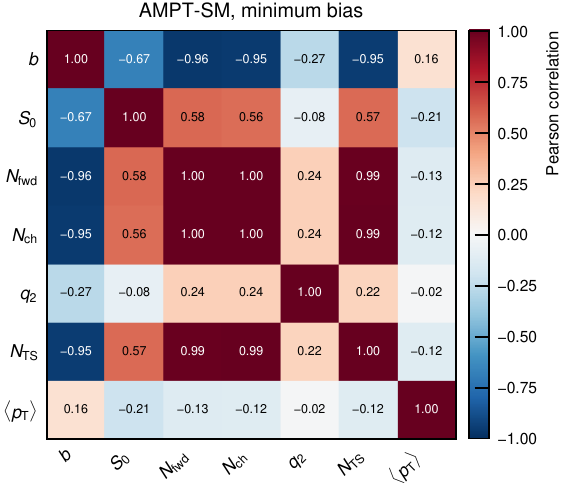}{a}\hspace{0.04\linewidth}\panelw{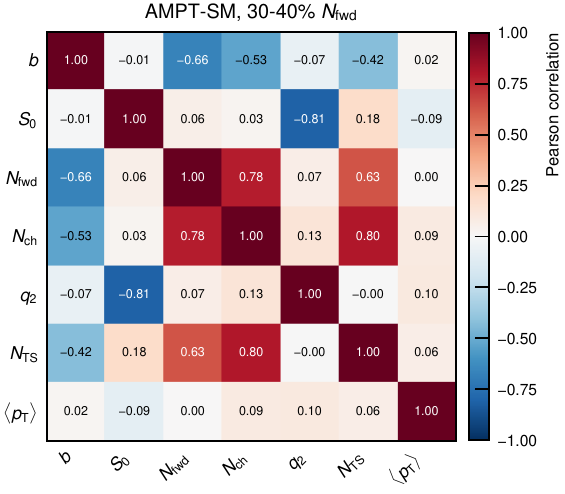}{b}
\caption{(Color online) Pearson correlation coefficients of the impact parameter $b$ and transverse spherocity $S_{0}$ with the input observables \Nfwd, \Nch, $q_{2}$, \NTS, and \mpt for \auau collisions at $\sqrtsNN=200$~GeV generated with \ampt. The correlations are shown for (a) minimum-bias events and (b) events within the \cent{30}{40} \Nfwd centrality class.}
\label{fig:corr}
\end{figure*}

Figure~\ref{fig:corr} shows the correlations between the targets and the input observables in \ampt. As shown in Fig.~\ref{fig:corr}(a), the three multiplicities \Nfwd, \Nch, and \NTS are strongly correlated with each other and negatively correlated with $b$, with $\rho\approx-0.95$. This is expected because more central collisions have smaller impact parameters and higher particle multiplicities. The transverse spherocity $S_0$ also depends on centrality, showing a correlation of $\rho\approx-0.7$ with $b$ and $\approx$ 0.6 with the multiplicities, while its correlations with \mpt and $q_2$ are weak. Similar trends are observed in Angantyr and HIJING. The minimum-bias correlations therefore favor multiplicity observables for both targets but do not show which inputs provide additional information about $S_0$ beyond its centrality dependence.

The correlations change in a fixed centrality class, as shown in Fig.~\ref{fig:corr}(b) for the \cent{30}{40} class. The correlations of $S_0$ with the multiplicities and $b$ become much weaker, with $\rho\approx0.2-0.25$ for \NTS and smaller values for the other multiplicities. Its correlation with \mpt is also weak, with $|\rho|\lesssim0.1$. In contrast, $q_2$ shows a strong negative correlation with $S_0$, with $\rho\approx-0.8$ in \ampt and approximately $-0.6$ in Angantyr and HIJING, as discussed further in Sec.~\ref{sec:model_dep}. Events with a more anisotropic azimuthal particle distribution tend to have larger $q_2$ and smaller $S_0$. Since $q_2$ is weakly correlated with the other observables within the centrality class, we retain \Nch together with $q_2$ to account for multiplicity-dependent fluctuations. For $b$, the correlation is stronger with \Nfwd, $\rho\approx-0.65$ to $-0.75$, than with \Nch, $\rho\approx-0.5$ to $-0.7$, or \NTS. The larger particle multiplicity in the forward acceptance, approximately 5--6.5 particles per participant in central collisions, reduces relative multiplicity fluctuations and provides a better estimate of the collision geometry. Based on these correlations, we select \Nfwd to estimate $b$ and the combination of \Nch and $q_2$ to estimate $S_0$.

Since \Nch, $q_2$, and $S_0$ are calculated using the same charged particles, their correlations partly arise from this shared particle sample. To examine this effect, we predict $S_0$ in $|\eta|<0.5$ using input observables calculated only from particles outside this region. In this case, $R^2$ falls below 0.06 within centrality classes. Similar results are obtained using \NTS and \mpt as inputs.

\subsection{Impact parameter}
\label{sec:b}

\begin{figure*}[t]
\centering
\panelw{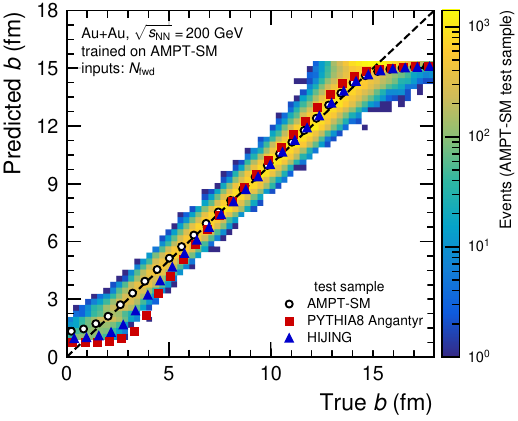}{a}\hspace{0.04\linewidth}\panelw{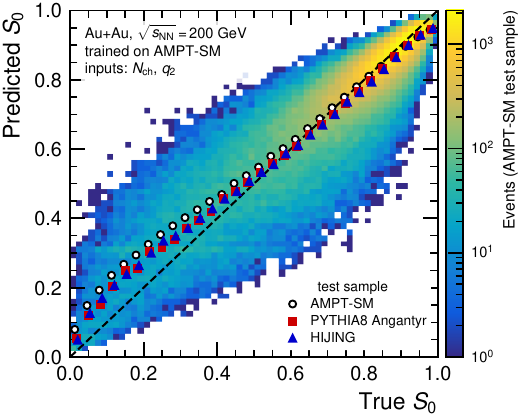}{b}
\caption{(Color online) True versus predicted values of (a) the impact parameter $b$, using \Nfwd as input, and (b) the transverse spherocity $S_0$, using \Nch and $q_2$ as inputs, for \auau collisions at $\sqrtsNN=200$~GeV. The XGBoost models are trained on \ampt. The two-dimensional histograms show the \ampt test events, while the dashed lines represent ideal predictions. The markers indicate the mean predicted values in bins of the true values for the test samples of \ampt (open circles), PYTHIA~8 Angantyr (squares), and HIJING (triangles).}
\label{fig:truthpred}
\end{figure*}

\begin{table*}[t]
\caption{Minimum-bias mean absolute error (MAE) and root-mean-square error (RMS) of the predictions, and the coefficient of determination ($R^2$) for $S_0$, averaged over nine \Nfwd centrality classes covering 0--90\%. The XGBoost models are trained and tested on the same event generator. The reference midrapidity input set, consisting of \Nch, \NTS, and \mpt, follows Ref.~\cite{Mallick:2021wop} and is evaluated using the same events for comparison.}
\label{tab:results}
\footnotesize
\begin{ruledtabular}
\begin{tabular}{llccccccccc}
 & & \multicolumn{3}{c}{MAE} & \multicolumn{3}{c}{RMS} & \multicolumn{3}{c}{$R^{2}$ in classes} \\
Target & Inputs & \ampt & Angantyr & HIJING & \ampt & Angantyr & HIJING & \ampt & Angantyr & HIJING \\
\hline
$b$ (fm) & \Nfwd & 0.45 & 0.41 & 0.47 & 0.60 & 0.60 & 0.63 & -- & -- & -- \\
 & \Nfwd, \Nch & 0.45 & 0.40 & 0.47 & 0.60 & 0.60 & 0.63 & -- & -- & -- \\
 & \Nch & 0.53 & 0.45 & 0.55 & 0.69 & 0.64 & 0.72 & -- & -- & -- \\
 & \Nch ($|\eta|<0.5$) & 0.55 & 0.48 & 0.58 & 0.73 & 0.68 & 0.75 & -- & -- & -- \\
 & \Nch, $N_{\mathrm{TS}}$, \mpt & 0.52 & 0.45 & 0.55 & 0.69 & 0.64 & 0.72 & -- & -- & -- \\
\hline
$S_{0}$ & \Nch, $q_{2}$ & 0.051 & 0.046 & 0.046 & 0.074 & 0.068 & 0.070 & 0.60 & 0.47 & 0.49 \\
 & \Nfwd, \Nch, $q_{2}$ & 0.051 & 0.046 & 0.046 & 0.074 & 0.068 & 0.070 & 0.60 & 0.47 & 0.49 \\
 & \Nch, $N_{\mathrm{TS}}$, \mpt & 0.062 & 0.054 & 0.054 & 0.085 & 0.078 & 0.079 & 0.30 & 0.23 & 0.25 \\

\end{tabular}
\end{ruledtabular}
\end{table*}

Figure~\ref{fig:truthpred}(a) shows the impact parameter predicted from \Nfwd using the XGBoost model trained on \ampt. For the \ampt test events, the predictions follow the diagonal, with an MAE of approximately 0.45~fm and an RMS of approximately 0.60~fm. The corresponding MAE values for models trained and tested on Angantyr and HIJING are approximately 0.41 and 0.47~fm, respectively, as reported in Table~\ref {tab:results}. Between $b\approx2$ and 12~fm, the mean prediction agrees with the true value within approximately 0.1~fm. Larger deviations appear at the edges of the distribution. For the most central collisions, the predictions tend toward higher values because $b$ is bounded below by zero. Above $b\approx15$~fm, the forward multiplicity becomes too small to distinguish very peripheral collisions. As a result, the predicted $b$ extends only to approximately 15~fm, although about 7\% of minimum-bias events have larger impact parameters.

When the \ampt-trained model is applied to Angantyr and HIJING, it tends to underestimate $b$ in central collisions and overestimate it in peripheral collisions. These deviations likely arise from differences in the relationship between forward multiplicity and impact parameter across the generators. For Angantyr, the mean deviation reaches approximately $-1.8$~fm at $b\approx2$--4~fm and $+0.7$~fm at $b\approx12$--14~fm. The corresponding deviations for HIJING are approximately $-0.9$ and $+0.3$~fm. Since the deviations have opposite signs in central and peripheral collisions, they partly cancel when averaged over minimum-bias events, as discussed further in Sec.~\ref{sec:model_dep}.

Within the \Nfwd centrality classes, the MAE ranges from approximately 0.2 to 0.4~fm for 0--50\% centrality, with the smallest errors in Angantyr, and increases to approximately 0.7~fm in the \cent{80}{90} class. Using the midrapidity reference input set, the minimum-bias MAE is approximately 0.52~fm in \ampt, comparable to the result reported in Ref.~\cite{Mallick:2021wop} for \pbpb collisions at $\sqrtsNN=5.02$~TeV. The corresponding results for Angantyr and HIJING are summarized in Table~\ref{tab:results}. Using \Nfwd instead reduces the MAE by approximately 10--15\% across all three generators. This improvement is observed across all centrality classes and is largest in central collisions. For example, in the \cent{0}{10} class of \ampt, the MAE decreases from approximately 0.50~fm with the midrapidity reference set to 0.37~fm with \Nfwd.

Table~\ref{tab:results} also shows that the midrapidity reference set gives nearly the same MAE as \Nch alone, with differences below 0.01~fm. This indicates that \NTS and \mpt provide little additional information about $b$ beyond the charged-particle multiplicity. Restricting the multiplicity acceptance to $|\eta|<0.5$ increases the MAE to approximately 0.48--0.58~fm, while adding \Nch to \Nfwd changes it by at most 0.005~fm. The better performance of \Nfwd is consistent with its larger particle multiplicity, approximately 1.4--1.8 times that in $|\eta|<1$, which reduces relative multiplicity fluctuations at fixed collision geometry. The XGBoost model also performs similarly to a simple multiplicity calibration. A lookup table based on the mean $b$ in 100 quantile bins of \Nfwd gives an RMS within 0.3\% of the XGBoost result.

\subsection{Transverse spherocity}
\label{sec:S0}

Figure~\ref{fig:truthpred}(b) shows the prediction of $S_0$ using \Nch and $q_2$. The mean prediction follows the diagonal for $S_0\gtrsim0.5$, which includes approximately 90\% of the events. At smaller values, particularly for $S_0<0.2$, the prediction is shifted toward higher values by approximately 0.1. This region is dominated by peripheral events with low particle multiplicities. When the trained \ampt model is applied to Angantyr and HIJING, the mean predictions are approximately 0.01--0.03 lower than those for \ampt over the full range, while showing a similar dependence on the true $S_0$.

The minimum-bias MAE is approximately 0.051 in \ampt and 0.046 in Angantyr and HIJING, compared with approximately 0.062 and 0.054, respectively, using the midrapidity reference input set, as shown in Table~\ref{tab:results}. The reference input set gives an MAE close to the value of 0.055 reported in Ref.~\cite{Mallick:2021wop} for \pbpb collisions at LHC energy. Adding \Nfwd to \Nch and $q_2$ changes the MAE by less than 0.001. The approximately 15--20\% improvement over minimum-bias events does not fully capture the difference between the two input sets. This is because much of the prediction error comes from peripheral events, while the overall variation of $S_0$ is strongly influenced by its centrality dependence, which both input sets reproduce.

Within individual centrality classes, the difference becomes more pronounced. The midrapidity reference set explains only $R^2\approx0.25$--0.3 of the $S_0$ variance on average, falling below 0.1 in the \cent{0}{10} class of Angantyr and HIJING. In comparison, \Nch and $q_2$ give $R^2\approx0.6$ in \ampt and approximately 0.5 in Angantyr and HIJING. The MAE increases from approximately 0.015 in central collisions to 0.1 in the most peripheral collisions, where $S_0$ is calculated from only a few tens of particles. The reference input set gives larger errors in central and midcentral collisions, by approximately a factor of 1.5 in \ampt, while the two approaches perform similarly in peripheral collisions, where multiplicity itself provides information about the event shape. Within a centrality class, the prediction is strongly correlated with $q_2$, with correlation coefficients between $-0.95$ and $-0.98$ in the \cent{30}{40} class, while its correlation with \Nch remains below approximately 0.3, as discussed in Sec.~\ref{sec:corrtrained}.

\begin{figure*}[t]
\centering
\threepanel{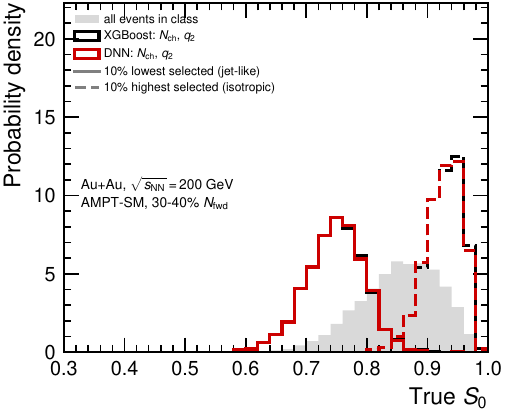}{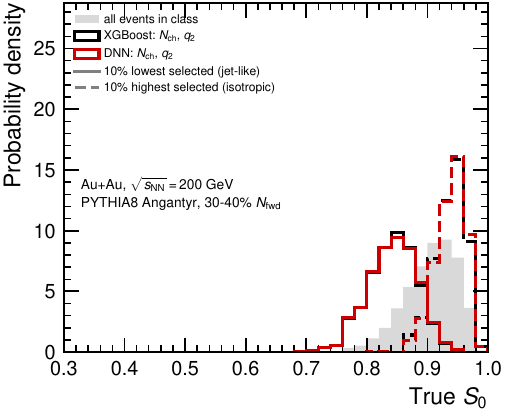}{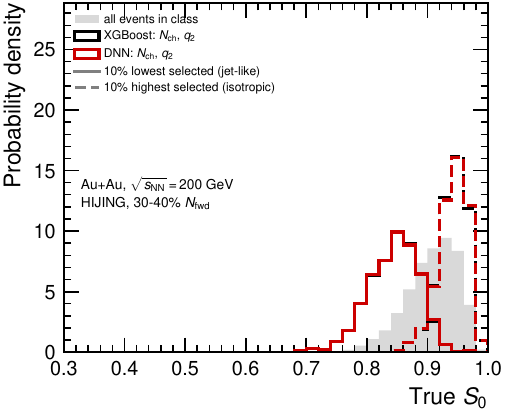}
\caption{(Color online) Distributions of the true $S_{0}$ for the 10\% of events with the lowest (jet-like, solid lines) and highest (isotropic, dashed lines) predicted $S_{0}$ within the \cent{30}{40} \Nfwd centrality class. Predictions are obtained using XGBoost (black) and a DNN (red), both trained with \Nch and $q_{2}$ as inputs. The shaded distribution represents all events in the same centrality class. All distributions are normalized to unit area. Results are shown for \auau collisions at $\sqrtsNN=200$~GeV generated with (a) \ampt, (b) PYTHIA~8 Angantyr, and (c) HIJING.}
\label{fig:select}
\end{figure*}

In an experimental analysis, the predicted $S_0$ is used to select jet-like and isotropic events within a given centrality class. Figure~\ref{fig:select} shows the true $S_0$ distributions of the 10\% of events with the lowest and highest predicted $S_0$ in the \cent{30}{40} class. In \ampt, the two selected groups are well separated, with a difference of approximately 0.18 between their mean true $S_0$ values. The separation is smaller in Angantyr and HIJING but remains visible. In \ampt, approximately 63\% of the events selected as jet-like belong to the 10\% with the lowest true $S_0$, compared with approximately 50\% in Angantyr and HIJING. The midrapidity reference input set gives a lower purity of approximately 35--40\%. The DNN, trained on the same events and with the same inputs, yields results similar to XGBoost, with purity differences of less than approximately 0.02 and comparable separation between the selected groups. The purity of the isotropic selection is lower, approximately 25--45\%, because events with strong azimuthal anisotropy generally have large $q_2$, while small $q_2$ values also occur in events with intermediate $S_0$ due to statistical fluctuations.

A selection based on $q_2$ alone, as used in event-shape engineering~\cite{Schukraft:2012ah}, gives nearly the same event selection as the ML estimators in the \cent{30}{40} class (not shown). Between 0 and 50\% centrality, using $q_2$ alone reduces $R^2$ by at most 0.06 and selection purity by at most 0.05 compared with the combined use of \Nch and $q_2$. In peripheral collisions, the multiplicity becomes more important. For example, in the \cent{80}{90} class, $R^2$ increases from approximately 0.3 with $q_2$ alone to 0.6 when \Nch is included. This is because fluctuations in $q_2$ depend on the number of particles, particularly at low multiplicity, so the same $q_2$ value does not necessarily correspond to the same $S_0$ at different \Nch.

To examine whether a more complex regression model is needed, we also construct a lookup table of the mean $S_0$ using 5 bins of \Nch and 20 bins of $q_2$ within each centrality class. The table is constructed using half of the test events and evaluated on the remaining half. Its performance is close to XGBoost, with $R^2$ differences of approximately 0.03 or less for 0--50\% centrality and 0.06 in peripheral collisions. These results indicate that the improvement over the multiplicity-based reference inputs comes mainly from the choice of observables, whereas the regression method plays a smaller role.

\subsection{Correlations after training}
\label{sec:corrtrained}

\begin{figure*}[t]
\centering
\begin{minipage}[t]{0.325\linewidth}\centering\img{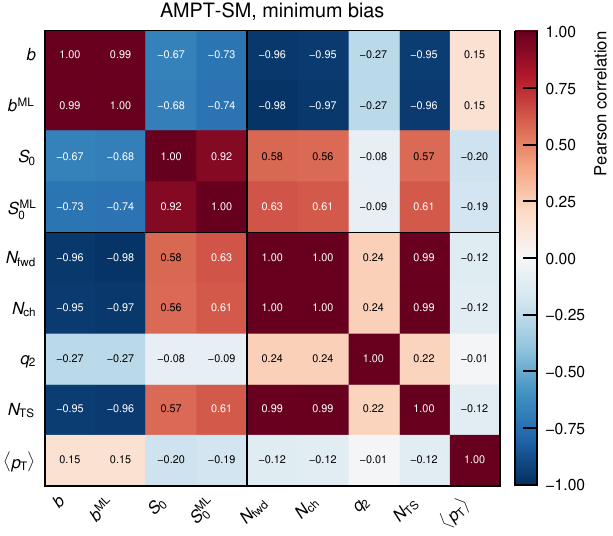}\\[-1pt](a)\end{minipage}\hfill
\begin{minipage}[t]{0.325\linewidth}\centering\img{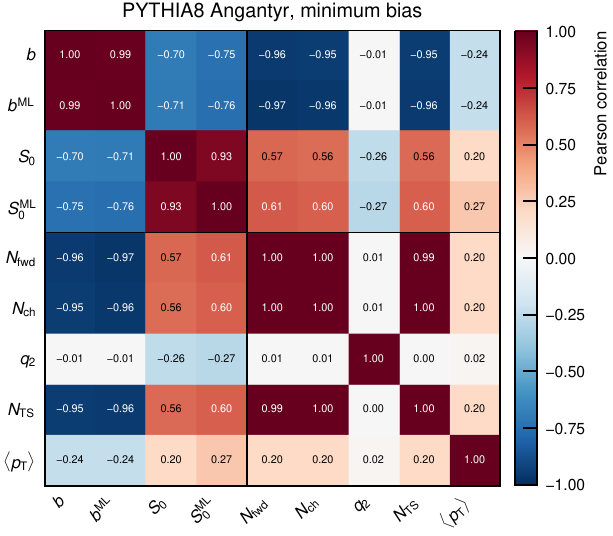}\\[-1pt](b)\end{minipage}\hfill
\begin{minipage}[t]{0.325\linewidth}\centering\img{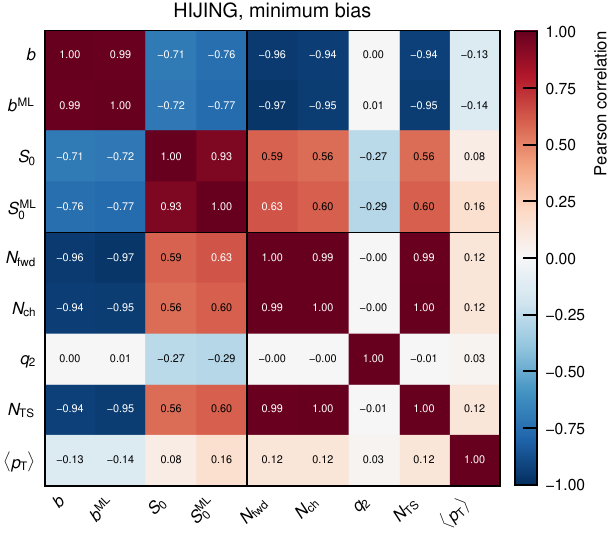}\\[-1pt](c)\end{minipage}\\[4pt]
\begin{minipage}[t]{0.325\linewidth}\centering\img{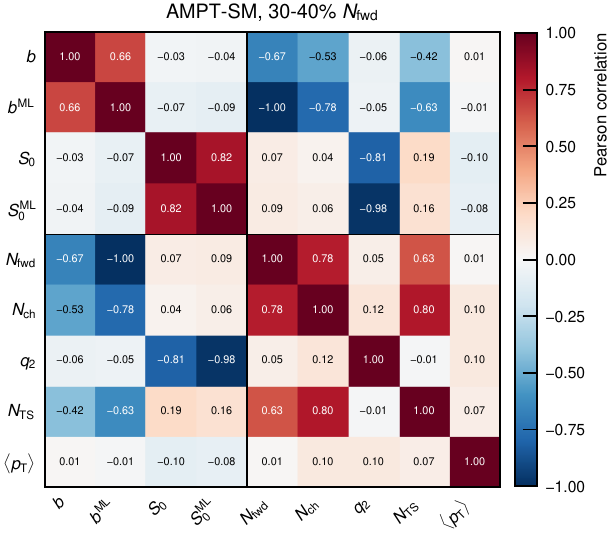}\\[-1pt](d)\end{minipage}\hfill
\begin{minipage}[t]{0.325\linewidth}\centering\img{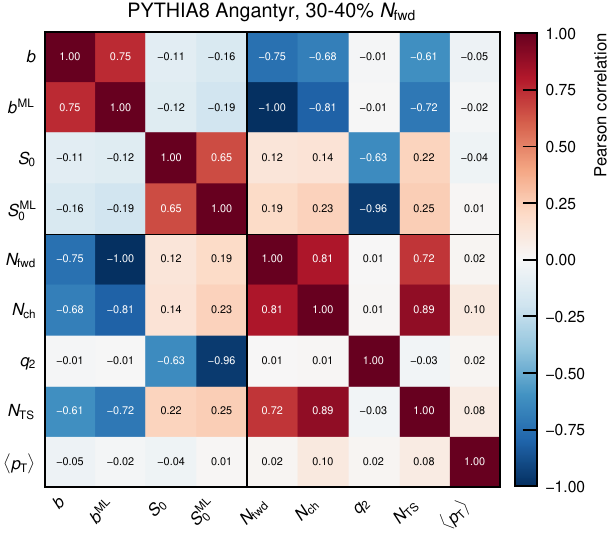}\\[-1pt](e)\end{minipage}\hfill
\begin{minipage}[t]{0.325\linewidth}\centering\img{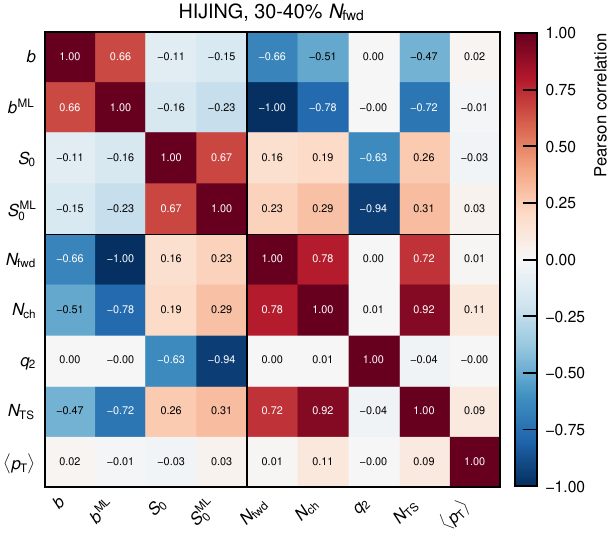}\\[-1pt](f)\end{minipage}
\caption{(Color online) Pearson correlation coefficients between the targets $b$ and $S_{0}$, their XGBoost predictions $b^{\mathrm{ML}}$ and $S_{0}^{\mathrm{ML}}$, and the input observables shown in Fig.~\ref{fig:corr}. The predictions use \Nfwd for $b$ and \Nch and $q_{2}$ for $S_{0}$. Results are shown for \auau collisions at $\sqrtsNN=200$~GeV generated with \ampt (left), PYTHIA~8 Angantyr (middle), and HIJING (right), for (a)--(c) minimum-bias events and (d)--(f) events within the \cent{30}{40} \Nfwd centrality class. Each XGBoost model is trained and tested on the same generator. The lines separate the targets and predictions from the input observables.}
\label{fig:corrtrained}
\end{figure*}

Figure~\ref{fig:corrtrained} extends the correlation matrices shown in Fig.~\ref{fig:corr} to include the ML predictions for all three event generators. The correlation coefficients are calculated using only events from the test samples. For minimum-bias events, as shown in Figs.~\ref{fig:corrtrained}(a)--(c), the correlation between the generator-level and predicted values is $\rho\approx0.99$ for $b$ and $\rho\approx0.92$ (0.93) for $S_0$ in \ampt (Angantyr and HIJING). Within the \cent{30}{40} centrality class, shown in Figs.~\ref{fig:corrtrained}(d)--(f), the correlations decrease to 0.66--0.75 for $b$ and to 0.82 (0.65--0.67) for $S_0$ in \ampt (Angantyr and HIJING), consistent with the reduction in $R^2$ reported in Table~\ref{tab:results}.

As expected, $b^{\mathrm{ML}}$ is strongly anticorrelated with \Nfwd, the only input observable used for its estimation. Within the same centrality class, $S_{0}^{\mathrm{ML}}$ is strongly anticorrelated with $q_2$, with $\rho\approx-0.98$ in \ampt and values ranging from $-0.96$ to $-0.94$ in Angantyr and HIJING, whereas the magnitude of its correlation with \Nch is less than about 0.3. The stronger correlation of $S_{0}^{\mathrm{ML}}$ with $q_2$ suggests that the latter carries most of the information used to estimate $S_0$ within this centrality class.

The predictions show stronger correlations with some observables than the corresponding true values. For example, in minimum-bias \ampt events, $\rho(S_{0}^{\mathrm{ML}},b)\approx-0.73$, compared with $\rho(S_{0},b)\approx-0.67$. Within the \cent{30}{40} centrality class, $\rho(S_{0}^{\mathrm{ML}},q_{2})\approx-0.98$, compared with $\rho(S_{0},q_{2})\approx-0.81$. This is expected because the regression model estimates the mean target value for a given set of inputs, while fluctuations not captured by those inputs remain in the true distribution. As a result, the predicted values are more strongly correlated with the input observables than the true values. The increase in correlation is approximately given by $1/\rho(S_{0},S_{0}^{\mathrm{ML}})$. This does not indicate a systematic bias in the mean prediction, which is discussed separately in Secs.~\ref{sec:b} and~\ref{sec:model_dep}.

These correlations are important when the predictions are used to select events. Within a centrality class, selecting events using $S_{0}^{\mathrm{ML}}$ is nearly equivalent to selecting them using $q_{2}$. As a result, measurements of observables correlated with $q_{2}$ in the same acceptance, such as elliptic flow, are more strongly affected by this selection than by a selection based on the true $S_{0}$. Similarly, within the \cent{30}{40} class, $b^{\mathrm{ML}}$ is negatively correlated with \NTS, with $\rho\approx-0.63$ in \ampt and approximately $-0.72$ in Angantyr and HIJING, compared with correlations of approximately $-0.42$ to $-0.61$ for the true $b$. This arises because the forward and midrapidity multiplicities fluctuate together. These effects should be considered when using the ML estimators to classify events for measurements at midrapidity.

\subsection{Model dependence}
\label{sec:model_dep}

\begin{figure*}[t]
\centering
\begin{minipage}{0.65\linewidth}\img{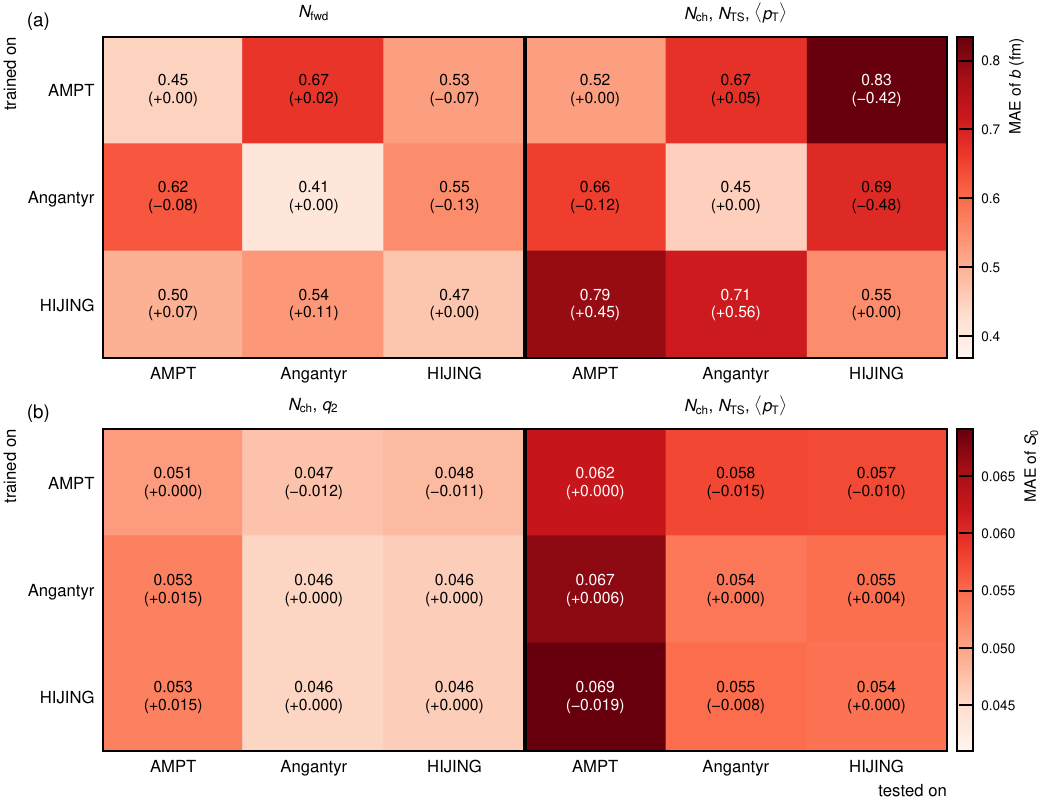}\end{minipage}
\caption{(Color online) Mean absolute error (MAE) of the XGBoost predictions for (a) the impact parameter $b$ and (b) the transverse spherocity $S_0$ in \auau collisions at $\sqrtsNN=200$~GeV, for all combinations of training generators (rows) and test generators (columns). The mean prediction bias is given in parentheses. In each panel, the inputs used in this work, \Nfwd for $b$ and \Nch and $q_2$ for $S_0$, are shown to the left of the vertical line. The reference inputs from Ref.~\cite{Mallick:2021wop}, \Nch, \NTS, and \mpt, are shown to the right. Both input sets are evaluated on the same events.}
\label{fig:crosssum}
\end{figure*}

Figure~\ref{fig:crosssum} shows the MAE and mean bias for each combination of training and test generators. The diagonal cells correspond to estimators trained and tested on events from the same generator. Comparison of the diagonal and off-diagonal cells within each column quantifies the dependence of the predictions on the training generator for a given test generator.

For the $b$ estimator based on \Nfwd, the MAE increases from 0.41--0.47~fm when the training and test generators are the same to 0.50--0.67~fm when they differ, while the magnitude of the mean bias does not exceed approximately 0.13~fm. Including \Nch in addition to \Nfwd yields similar results. Estimators based on midrapidity observables exhibit a stronger dependence on the training generator. For the reference set of observables from Ref.~\cite{Mallick:2021wop}, the MAE reaches 0.63--0.83~fm when the training and test generators differ. In four of the six cross-generator combinations, the magnitude of the mean bias ranges from 0.40 to 0.56~fm, compared with at most 0.13~fm for the estimator based on \Nfwd. Using \Nch alone also results in biases of up to 0.5~fm.

The largest biases occur when transferring models between HIJING and the other two generators. In particular, a model trained on HIJING tends to predict larger impact parameters for \ampt and Angantyr events. This difference is likely related to variations in particle production between the generators. The number of charged particles per participant differs by approximately 20--35\% at midrapidity, compared with 10--25\% in the forward acceptance. Consequently, a model trained on one generator learns its relationship between multiplicity and $b$, which does not necessarily hold for another generator. In experimental analyses, the relationship between multiplicity and collision geometry is typically calibrated using multiplicity percentiles and a Glauber model, which reduces sensitivity to differences in the overall multiplicity scale. The cross-generator results therefore represent an estimate of the model dependence without such calibration. They show that using forward multiplicity reduces the sensitivity of the $b$ prediction to the event generator.

The $S_0$ estimator shows a weak dependence on the training generator. Models trained on Angantyr and HIJING perform similarly when applied to each other's events. When transferring models between \ampt and the other generators, the MAE changes by at most 0.002, with a mean bias of approximately 0.01--0.015. The bias has opposite signs depending on the direction of the transfer, likely because a given $q_2$ corresponds to a stronger deviation from isotropy in \ampt, where collective effects contribute to the azimuthal anisotropy. Since the event selection depends mainly on the ordering of predicted $S_0$ values within a centrality class, the purity changes by at most approximately 0.03. Adding \Nfwd to \Nch and $q_2$ does not improve the performance. With the midrapidity reference inputs of Ref.~\cite{Mallick:2021wop}, the mean bias remains similar, reaching approximately 0.02, but the MAE is larger for all training and test combinations, ranging from approximately 0.054 to 0.069.

The DNN gives results similar to XGBoost when trained and tested on the same generator, with MAE differences below 0.003~fm for $b$ and 0.001 for $S_0$. When applied to a different generator, the two methods differ by up to approximately 0.03~fm for $b$ using \Nfwd, compared with approximately 0.1~fm using the midrapidity reference set. The larger difference with the reference inputs suggests that extrapolation to the multiplicity range of another generator is more sensitive to the regression method. Reducing the training sample to 0.3 million events changes the MAE by less than 0.005~fm for $b$ and 0.001 for $S_0$.

\section{Conclusions}
\label{sec:conclusions}

We studied the event-by-event estimation of the impact parameter ($b$) and transverse spherocity ($S_0$) at the generator level in $\auau$ collisions at $\sqrtsNN=200$~GeV using AMPT with string melting, PYTHIA~8 Angantyr, and HIJING. Two machine-learning methods were employed: gradient-boosted decision trees implemented in XGBoost and deep neural networks (DNNs). The input observables were selected based on their correlations with $b$ and $S_0$ within centrality classes. For comparison, we also considered the set of midrapidity observables used in a previous study of $\pbpb$ collisions~\cite{Mallick:2021wop}. To investigate the dependence of the predictions on the choice of input observables and the event generator used for training, the regression models were trained separately on events from each generator and applied to events from the other two without retraining.

Using the charged-particle multiplicity in the forward pseudorapidity region ($2.0<|\eta|<4.9$), we obtained a mean absolute error (MAE) of 0.41--0.47~fm for $b$, corresponding to a reduction of 10--15\% relative to that obtained with the reference midrapidity observables. The improvement was most pronounced in central collisions. When trained on events from one generator and applied to events from another without retraining, the estimator based on forward multiplicity exhibited a mean bias of about 0.13~fm, compared with values of up to 0.5~fm obtained using the midrapidity observables. This difference is consistent with the greater model dependence of particle production at midrapidity.

For transverse spherocity, the inclusion of the reduced second-order flow vector $q_2$ together with the charged-particle multiplicity \Nch reduced the MAE from 0.054--0.062 to 0.046--0.051 relative to the reference input set. Within individual centrality classes, the fraction of the $S_0$ variance explained by the regression increased from about 0.25 to 0.5--0.6. The performance of the $S_0$ estimator showed little sensitivity to the choice of event generator used for training.

The DNN and XGBoost yielded comparable prediction accuracies. For $b$, similar accuracy was achieved with a lookup-table estimator based on \Nfwd. For $S_0$, event selection based on $q_2$ alone yielded results comparable to those obtained with the ML estimators in central and midcentral collisions, while the inclusion of \Nch improved the estimation of $S_0$ in peripheral collisions.

Since \Nch, $q_2$, and $S_0$ are calculated from the same set of particles, their correlations arise in part from the use of a common particle sample. Event selection based on these observables may therefore introduce autocorrelations in subsequent measurements involving the same particles. Using nonoverlapping particle samples for event selection and physics measurements would suppress such autocorrelations, potentially at the expense of estimation accuracy.

\section*{Acknowledgements}
The authors thank S.~Kabana for fruitful discussions and
valuable input during the development of this work.
This work was supported by the U.S. Department of Energy
under Grants No.~DE-FG02-92ER40713 and No.~DE-FG02-94ER40865.

\bibliographystyle{utphys}
\bibliography{bib,newrefs}

\end{document}